\documentclass[sigconf,natbib=false]{acmart}
\AtBeginDocument{%
  }

\setcopyright{cc}
\setcctype[4.0]{by}

\copyrightyear{2027}
\acmYear{2027}
\acmConference[SAC '27]{The 42nd ACM/SIGAPP Symposium on Applied Computing}{April 05--09, 2027}{Gwangju, Republic of Korea}
\acmBooktitle{The 42nd ACM/SIGAPP Symposium on Applied Computing (SAC '27), April 05--09, 2027, Gwangju, Republic of Korea}
\acmDOI{10.1145/3863959.3873300}
\acmISBN{979-8-4007-3136-5/2027/04}

\usepackage{array,booktabs}
\usepackage{amsmath}
\usepackage{algorithm}
\usepackage{algorithmic}
\usepackage{subcaption}

\RequirePackage[
  datamodel=acmdatamodel,
  style=acmnumeric,
  ]{biblatex}

\begin{document}

\title{SUSTAIN-ATT\&CK: Multimodal Technique Attribution
under Restricted Log Access}
\renewcommand{\shorttitle}{SUSTAIN-ATT\&CK}


\author{Yang Chen}
\affiliation{%
  \institution{University of Bristol}
  \city{Bristol}
  \country{UK}}
\email{lu25182@bristol.ac.uk}

\author{Rasheed Hussain}
\affiliation{%
  \institution{University of Bristol}
  \city{Bristol}
  \country{UK}}
\email{Rasheed.Hussain@bristol.ac.uk}

\author{Dimitra Simeonidou}
\affiliation{%
  \institution{University of Bristol}
  \city{Bristol}
  \country{UK}}
\email{Dimitra.Simeonidou@bristol.ac.uk}

\renewcommand{\shortauthors}{Y. Chen et al.}

\begin{abstract}
Privacy policies can restrict access to logs needed to identify adversarial techniques in large-scale edge–cloud systems that enable future networks, including 6G. This paper presents SUSTAIN-ATT\&CK, a novel framework that integrates multimodal temporal graph modeling with cyber threat intelligence (CTI) for ATT\&CK technique attribution. The graph represents a limited amount of logs, metrics, and security alerts to capture relationships across modalities and time series. CTI supplies threat knowledge about techniques and their relationships to guide prediction refinement. The proposed framework is evaluated separately on the CAM-LDS benchmark dataset and on a real-world national-scale experimentation testbed at Smart Internet Lab. 
The results show that SUSTAIN-ATT\&CK achieves combined precision
and recall scores of $54.88\%$ on CAM-LDS and $56.94\%$ on testbed experimentation 
even when approximately $75\%$ of private log
records are withheld.
\end{abstract}



\maketitle
\setlength{\emergencystretch}{1em}
\begingroup
\setlength{\textfloatsep}{8pt plus 3pt minus 2pt}
\setlength{\dbltextfloatsep}{8pt plus 3pt minus 2pt}
\setlength{\floatsep}{6pt plus 3pt minus 2pt}
\setlength{\dblfloatsep}{6pt plus 3pt minus 2pt}
\setlength{\intextsep}{6pt plus 3pt minus 2pt}
\setlength{\abovecaptionskip}{7pt}
\setlength{\abovedisplayskip}{2.5pt plus 2pt minus 1pt}
\setlength{\belowdisplayskip}{2.5pt plus 2pt minus 1pt}

\section{Introduction}
\label{sec:introduction}

MITRE ATT\&CK provides a structured knowledge base for characterising
adversary behavior in terms of tactics, techniques, and
sub-techniques~\cite{mitre_attack}. The Cybersecurity and Infrastructure Security Agency (CISA) recommends mapping observed
adversary activity to ATT\&CK, to support consistent threat analysis and
information sharing~\cite{cisa_attack_mapping}. In addition, ATT\&CK annotations have been integrated into prominent Endpoint Detection and Response (EDR), Security Information and Event Management (SIEM), and community detection rule sets~\cite{virkud2024endpoint}. However, reliable
threat technique attribution depends on the telemetry available to the
analysis pipeline. In distributed edge--cloud systems \cite{shahhosseini2022online}, the policies for data sharing
and access control may restrict the release of
privacy-sensitive log sources to a centralised attribution
service~\cite{kern2022d3tect, longo2025anonymization}. Consequently, the attribution service
may observe only policy-permitted logs, numerical metrics,
and sanitised security alerts. This limited observation
motivates ATT\&CK technique attribution from heterogeneous evidence
without access to the withheld private log information.

Under this restricted evidence view, security alerts remain valuable
because they encode security assessments of potentially
malicious activity when the corresponding raw telemetry cannot be
released to the attribution service. Correlation across heterogeneous
alerts can improve attack detection and reconstruct distributed
multi-stage activity
\cite{roelofs2024harmony,haas2018gac}, while joint analysis of alerts
and logs can identify resource dependencies that cannot be inferred
from individual records alone
\cite{safarzadeh2020hal}. However, alert semantics depend on
specific rules and thresholds, where some attack steps may not trigger corresponding alerts. Moreover, such alerts may also introduce redundant evidence when their underlying events are already represented in the permitted logs. CAM-LDS further shows that attack manifestations
vary across telemetry sources, so signature-based alerts cannot capture all ATT\&CK technique manifestations
\cite{landauer2026camlds}. To this end, reliable ATT\&CK technique
attribution requires temporal and provenance-aware integration of
permitted logs, numerical metrics, and alerts rather than only
alerts.

Prior work has been conducted on several closely related but methodologically
distinct security analysis tasks. APIMatch maps Android API
descriptions to ATT\&CK techniques~\cite{li2026apimatch}, and automated
Tactics, Techniques,
and Procedure (TTP) extraction assigns adversarial actions in CTI reports
to those techniques~\cite{buchel2025ttp}. POIROT aligns
CTI-derived attack-behavior graphs with kernel audit records for threat
hunting~\cite{milajerdi2019poirot}, while alert correlation
primarily addresses attack detection and multi-stage attack
reconstruction~\cite{roelofs2024harmony,haas2018gac}. These methods do
not directly address calibrated multi-label technique attribution under
policy-defined access restrictions for privacy-sensitive log data. This research gap motivates a  multimodal temporal
framework that retrieves and prioritises CTI knowledge through
its consistency with the available operational evidence, thereby enabling
calibrated ATT\&CK technique predictions under restricted visibility of telemetry.

To fill the gaps, this paper presents SUSTAIN-ATT\&CK, which combines multimodal temporal modeling with CTI
retrieval to attribute ATT\&CK techniques under restricted log
access. The main contributions are as follows:

\begin{itemize}
    \item \textbf{Problem formulation under restricted logs.}
    Temporal multimodal ATT\&CK attribution is formulated over
    permitted logs, metrics, and upstream alerts. The formulation
    specifies log release constraints, temporal evidence
    availability, and requirements for evidence-based
    prediction refinement.
    \item \textbf{Temporal evidence integration and CTI refinement.}
    SUSTAIN-ATT\&CK combines temporal encoders, graph aggregation,
    and technique attention to estimate initial technique scores.
    Retrieval from a fixed CTI report collection supports
    candidate score adjustment before thresholds
    determine the predicted technique set.
    \item \textbf{Benchmark and testbed evaluation.}
    The evaluation combines the CAM-LDS benchmark with real-world implementation on Smart Internet Lab's country-scale experimentation platform, called JOINER\footnote{\url{https://joiner.org.uk/}}. Experiments compare the proposed framework against adapted baselines
and assess component contributions and robustness under
restrictions on private logs.
\end{itemize}

\section{Related Work}
\label{sec:related_work}
\subsection{ATT\&CK Technique Attribution}
MITRE ATT\&CK organises adversarial behavior into TTP~\cite{mitre_attack}. Automatic technique mapping has
primarily been investigated from CTI reports and software interface descriptions. B\"uchel
et al.~\cite{buchel2025ttp} developed automated TTP extraction from CTI
reports and showed that inconsistent ontologies, datasets,
and evaluation settings limit fair comparisons across methods.
APIMatch-ATT\&CK~\cite{li2026apimatch} mapped Android API descriptions
to Mobile ATT\&CK techniques with semantic similarity and
retrieval-augmented language models. However, these solutions infer
technique associations from static descriptions rather than a specific observation window.
Virkud et al.~\cite{virkud2024endpoint}
further identified inconsistencies in ATT\&CK annotations across endpoint
detection rulesets. Moreover, security alerts may carry rule-derived ATT\&CK
annotations, which are considered as auxiliary evidence rather
than independent ground truth. Therefore, technique attribution requires correlating
security alerts with their supporting telemetry and grounding candidate
techniques in CTI.

\subsection{Alert Correlation and CTI-Guided Analysis}
Correlating heterogeneous security evidence can improve the
interpretation of adversarial activity. Roelofs et al.~\cite{roelofs2024harmony} combined alerts from multiple
detection systems for operational attack, providing multi-detector alert integration, but did not address fine-grained
technique attribution under restricted visibility. External CTI can complement this integration by offering
descriptions of attack techniques and their relationships.
AttacKG~\cite{li2022attackg} constructed technique knowledge
graphs from CTI reports, while POIROT~\cite{milajerdi2019poirot} aligned
CTI-derived query graphs with provenance graphs constructed from audit
records. Similarly, in KnowHow~\cite{meng2025knowhow}, the authors mapped high-level CTI knowledge to
low-level system events and reasoned about the temporal relationships
among attack steps. These studies motivate aligning CTI-derived
candidate techniques with the operational evidence available in each
attribution window. However, such analysis depends on the telemetry that the downstream security service can access, particularly when
privacy-sensitive log information is subject to sharing restrictions. 

\subsection{Security Analytics under Restricted Data Sharing}
Data-sharing constraints can restrict the telemetry available for
security analysis. D3TECT~\cite{kern2022d3tect} ranked data sources
using ATT\&CK and CTI while accounting for privacy restrictions.
Longo et al.~\cite{longo2025anonymization} proposed real-time
anonymisation to protect industrial information while preserving
behavioural anomaly-detection performance. These contributions concern source selection and data protection rather than technique attribution
from policy-permitted evidence. Missing-modality learning addresses
a complementary aspect of incomplete evidence. Ma et
al.~\cite{ma2022multimodal} showed that multimodal Transformers are
sensitive to missing inputs and that fusion robustness depends on the
dataset. However, withholding selected private log sources or fields
differs from removing an entire modality. This partial loss of evidence
motivates assessing not only attribution accuracy but also the
calibration of predicted probabilities. Guo et
al.~\cite{guo2017calibration} investigated post-hoc probability
calibration, and Ovadia et al.~\cite{ovadia2019can} showed that
calibration can deteriorate under distribution shift. These findings
motivate evaluating both attribution accuracy and calibration under
sharing restrictions for private logs. The main challenge is to combine
permitted logs, metrics, and alerts with CTI support without accessing
restricted log information.
\section{System Model and Problem Formulation}
\label{sec:system_model}
This section defines the monitoring architecture and access
constraints, then formulates ATT\&CK technique attribution and
decision refinement with permitted telemetry and external CTI.
\subsection{Monitoring Architecture and Access Model}
\label{subsec:architecture_access}

Consider an edge--cloud system where monitored hosts and
services generate logs, metrics, and alerts. The resulting evidence captures
system and application events, time-varying operational measurements,
and detector-generated assessments of potentially suspicious activity.
Consistent with the differences between observed events and detector
outputs in contextual security analysis~\cite{van2022deepcase},
alerts play the role of derived security evidence rather than
ground-truth of ATT\&CK technique annotations.

Figure~\ref{fig:monitoring_access} illustrates the access boundary and
the evidence available to the attribution service. A log filter
enforces a fixed log-release policy $\pi_L$ that specifies which
log records may cross this
boundary~\cite{swamy2008release,slagell2006flaim}. Log records withheld
under $\pi_L$ remain within the authorised telemetry domain.
Permitted logs are forwarded to the attribution service alongside
raw metrics and previously generated upstream alerts, both of which
are released without modification. The restriction imposed by
$\pi_L$ applies specifically to direct log access, although released
alerts may convey information about activity recorded in withheld logs.

The trusted telemetry components comprise the telemetry collectors,
protected log storage, upstream monitoring components, and log filter.
These components are assumed to preserve evidence integrity, consistent
with the explicit trust placed in audit infrastructure from prior research for
threat hunting~\cite{milajerdi2019holmes}. The log filter is
assumed to apply $\pi_L$ correctly to every log record exported through
the interface, reflecting the principle of complete
mediation~\cite{saltzer1975protection}. The attribution service operates outside of this trusted telemetry
domain without direct query access to withheld log records. Analysis is restricted to
released evidence and fixed analysis artifacts. The boundary defines
a logical separation of access privileges that does not require
physical separation. The model addresses restricted log access,
leaving cryptographic privacy and protection against inference from
released alerts or predictions outside its scope.

\begin{figure}[ht]
  \centering
  \includegraphics[width=\linewidth, trim={0.6cm 0.6cm 0.6cm 0.6cm},clip]{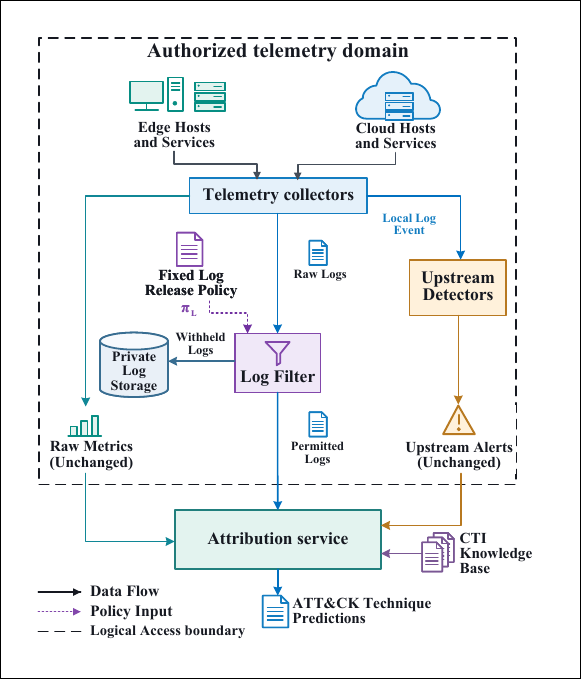}
  \caption{Monitoring architecture and logical access boundary. The policy \(\pi_L\) restricts log export, while metrics and upstream alerts are released unchanged. Withheld logs remain within the authorised telemetry domain. Alerts constitute derived evidence.}
  \label{fig:monitoring_access}
\end{figure}

\subsection{Temporal Evidence under Log Release Policies}
\label{subsec:temporal_evidence}

Temporal context supports the interpretation of detector outputs and
recorded system activity~\cite{van2022deepcase,cheng2024kairos}.
An attribution instance $i$ includes the monitored hosts or services
in scope $\mathcal H_i$ during $(t_i-\Delta,t_i]$, where $t_i$ denotes
the decision time. The interval and monitored scope are determined
without reference to technique labels for evaluation. The timestamp $\tau(x)$ denotes the observation time recorded for a released record $x$. For an alert, this timestamp records alert generation, while any
reported activity start and end times remain separate attributes.
The receipt time $\rho(x)$ denotes when the attribution service
receives $x$. All timestamps share a common time reference.

The source streams $\mathcal L$, $\mathcal M$, and $\mathcal A$
contain logs, metrics, and alerts, respectively. The log filter
applies the log selection operator
\begin{equation}
  R^L_{\pi_L}(\mathcal L)
  = \{\ell\in\mathcal L \mid \pi_L(\ell)=1\},
  \label{eq:log_release}
\end{equation}
where $\pi_L(\ell)=1$ indicates that the policy permits export of
record $\ell$. The window operator selects records from a released
stream $\mathcal S$ as follows:
\begin{equation}
  \begin{split}
  \mathsf W_i(\mathcal S)=\{x\in\mathcal S\mid {}&
    \mathcal H(x)\cap\mathcal H_i\neq\varnothing,\\
    &t_i-\Delta<\tau(x)\leq t_i,\quad \rho(x)\leq t_i\},
  \end{split}
  \label{eq:evidence_window}
\end{equation}
where $\mathcal H(x)$ contains the host or service identifiers
reported in record $x$. The constraint $\rho(x)\leq t_i$ restricts
the decision to records received by $t_i$. An evaluation must
specify a replay assumption when receipt timestamps are unavailable.

The evidence available to the attribution service is $E_i^{\pi_L}=\bigl(L_i^{\pi_L},M_i,A_i\bigr)$,
where $L_i^{\pi_L}=\mathsf W_i\bigl(R^L_{\pi_L}(\mathcal L)\bigr)$,
$M_i=\mathsf W_i(\mathcal M)$, and $A_i=\mathsf W_i(\mathcal A)$.
The window operator selects observations without modifying their
contents. The source stream $\mathcal L$ appears in the system
definition but is unavailable to the attribution service. An empty
telemetry set does not establish inactivity, since observations may
be unavailable or log records may be withheld under $\pi_L$.
Source availability can be established only when the release
interface provides the corresponding collection status.

A temporal evidence graph
$\mathcal G_i=\Phi_{\theta}(E_i^{\pi_L})$ represents released
observations and the entities identified in those observations.
Edges encode recorded interactions, temporal order, shared entities,
and documented dependencies between alerts and source records.
The graph links an alert to a released log record only when released
metadata identifies that record as an input to alert generation.
Temporal proximity and shared entity identifiers alone do not
establish derivation or causality. Source references may identify
withheld records without providing access to the referenced content.
The graph leaves dependencies unspecified when source metadata is
unavailable, so missing links do not imply independence among logs,
metrics, and alerts.
\subsection{ATT\&CK Technique Attribution with CTI Support}
\label{subsec:cti_attribution}

Technique attribution predicts the ATT\&CK techniques occurring in
each instance from the released evidence represented by $\mathcal G_i$.
The technique label set $\mathcal T=\{T_1,\ldots,T_K\}$ is drawn
from a fixed ATT\&CK release. Annotation rules specify the granularity
of techniques and subtechniques before evaluation.
The complete target set $Y_i\subseteq\mathcal T$ comprises techniques
occurring within the scope and interval of instance $i$, although
available annotations may reveal only part of this set. Multiple
techniques may occur within one instance, so the target is represented
by $\mathbf y_i\in\{0,1\}^{K}$ with
$y_{ik}=\mathbf 1[T_k\in Y_i]$, where $\mathbf 1[\cdot]$ denotes
the indicator function. Reference annotations are established
independently of input alerts. The indicator $o_{ik}$ equals one
when these annotations determine whether $T_k$ occurs in instance
$i$, and zero when the status is unknown. Empirical errors are
counted only for labels with $o_{ik}=1$.

External CTI is represented by a graph $\mathcal K_0$ with typed
entities and relations, consistent with structured models of
heterogeneous threat intelligence~\cite{gao2022hincti}. Each CTI
statement describes an entity, activity, or relation reported by an
external source. The graph retains the source of each statement and
the mapping to the technique label set. The CTI snapshot denotes
the graph version fixed before evaluation and contains no annotations
derived from the evaluation instances.

According to the observed activity represented by
$\mathcal G_i$~\cite{meng2025knowhow}, the attribution service retrieves CTI context from the fixed snapshot as follows:
\begin{equation}
  \mathcal K_i
    =\operatorname{Retrieve}_{\theta}(\mathcal G_i,\mathcal K_0),
  \label{eq:cti_context}
\end{equation}
where $\operatorname{Retrieve}_{\theta}$ denotes the retrieval
function parameterised by $\theta$. Retrieved CTI statements support
a local technique hypothesis only through a correspondence with
released evidence~\cite{milajerdi2019poirot}. CTI neither supplies missing
log records nor ensures that a reported attack step occurred in
the monitored system. Absence from retrieved CTI does not imply
that a technique is absent from the instance.

The initial prediction selects techniques whose scores meet the
corresponding decision thresholds:
\begin{equation}
  \widehat Y_i^{(0)}
    =\{T_k\in\mathcal T\mid s_{ik}\geq\gamma_k\},
  \label{eq:initial_attribution}
\end{equation}
where $\mathbf s_i=(s_{i1},\ldots,s_{ik},\ldots,s_{iK})=f_{\theta}(\mathcal G_i,\mathcal K_i)\in[0,1]^K$
denotes the score vector for instance $i$, and $\gamma_k$ is the corresponding threshold
determined from the validation set. The collection $\theta$ contains
parameters for evidence representation, CTI retrieval, and technique
attribution. 
Each score indicates model support for a particular technique, allowing multiple techniques to receive high scores within the same observation window. When scores are interpreted as probabilities,
calibration checks whether each technique occurs at the predicted
rate among instances assigned similar scores~\cite{guo2017calibration}.

\subsection{Problem Formulation under Restricted Log Access}
\label{subsec:decision_refinement}

The attribution task identifies the ATT\&CK techniques occurring
within the scope and interval of instance $i$ from released evidence
$E_i^{\pi_L}$ and the fixed CTI snapshot $\mathcal K_0$. An
attribution pipeline $\Psi$ produces a prediction
$\widehat Y_i\subseteq\mathcal T$ for the target set $Y_i$.
The class $\mathfrak F_{\pi_L}$ contains attribution pipelines that
satisfy the access restrictions and the evidence support condition
in \eqref{eq:refinement_support}. Each pipeline operates on
released evidence and fixed analysis artifacts without querying withheld log records
or accessing reference annotations for the instance during inference.

The attribution loss assigns separate penalties to false attributions
and missed techniques by
\begin{equation}
  \ell(\widehat Y,Y)
    =\lambda_{\mathrm{FP}}|\widehat Y\setminus Y|
     +\lambda_{\mathrm{FN}}|Y\setminus\widehat Y|,
  \label{eq:attribution_loss}
\end{equation}
where $|\widehat Y\setminus Y|$ counts false attributions to techniques
absent from the target set $Y$, and $|Y\setminus\widehat Y|$ counts
target techniques missed by the prediction $\widehat Y$.
The positive weights $\lambda_{\mathrm{FP}}$ and
$\lambda_{\mathrm{FN}}$ specify the cost of each false attribution
and missed technique, respectively. A larger ratio
$\lambda_{\mathrm{FP}}/\lambda_{\mathrm{FN}}$ increases the relative
penalty for false attributions. The problem is formulated to minimise the expected
cost of technique classification errors under restricted log access as follows:
\begin{equation}
  \min_{\Psi\in\mathfrak F_{\pi_L}}
  \quad
  \mathbb E_{(E^{\pi_L},Y)\sim\mathcal D_{\pi_L}}
    \bigl[\ell\bigl(\Psi(E^{\pi_L};\mathcal K_0),Y\bigr)\bigr],
  \label{eq:attribution_objective}
\end{equation}
where $\mathcal D_{\pi_L}$ denotes the joint distribution
of released evidence $E^{\pi_L}$ and target technique sets $Y$
under policy $\pi_L$. Empirical error counts and derived metrics
are computed only from labels with $o_{ik}=1$ when annotations
are incomplete.

Prediction refinement revises the initial technique set
$\widehat Y_i^{(0)}$ to produce the final prediction evaluated by
the attribution loss. The candidate set $\mathcal C_i\subseteq\mathcal T$
contains techniques selected from the attribution scores
and retrieved CTI context without reference labels. The final
prediction is given by
\begin{equation}
  \begin{split}
  \widehat Y_i
    &=\Psi(E_i^{\pi_L};\mathcal K_0)\\
    &=\mathcal R_{\eta}
      \bigl(\widehat Y_i^{(0)},\mathbf s_i,
            \mathcal C_i,\mathcal G_i,\mathcal K_i\bigr),
  \end{split}
  \label{eq:refinement}
\end{equation}
where $\eta$ specifies the refinement rule fixed before evaluation.
The rule may retain or remove techniques from the initial set.

The refinement rule adds only candidate techniques that satisfy
the evidence support criterion by
\begin{equation}
    \widehat Y_i\setminus\widehat Y_i^{(0)}\subseteq\{T_k\in\mathcal C_i\mid
      g_{\eta}(T_k,\mathcal G_i,\mathcal K_i)=1\},
  \label{eq:refinement_support}
\end{equation}
where $g_{\eta}(T_k,\mathcal G_i,\mathcal K_i)\in\{0,1\}$ indicates
whether $T_k$ satisfies the criterion. The criterion assesses
correspondences between released observations and relevant CTI statements.
Support may arise from released alerts or metrics when relevant
logs are withheld, although an association present only in CTI
is insufficient for adding a technique. A missing record does
not constitute evidence against a technique when the record could
have been withheld or uncollected. An empty prediction denotes
the absence of a selected technique without establishing benign
activity. These requirements constrain the evidence supporting
refinement without ensuring that accepted techniques are correct.

Model parameters, thresholds, and refinement rules are selected
without evaluation labels or telemetry unavailable at the decision
time, consistent with established guidance on avoiding data snooping
in security research~\cite{arp2022dos}. The CTI snapshot and all
analysis parameters remain fixed during the evaluation. The contribution
of refinement is assessed through the attribution objective in
\eqref{eq:attribution_objective} under the same access
constraints.

\section{SUSTAIN-ATT\&CK Framework}
\label{sec:framework}
SUSTAIN-ATT\&CK integrates temporal evidence graph modeling with CTI
for ATT\&CK technique attribution under access constraints in
Section~\ref{sec:system_model}. Modality encoders, graph aggregation,
and technique attention estimate initial scores from released logs,
metrics, and upstream alerts. Released log text guides retrieval
from a fixed CTI snapshot to support candidate score refinement.
Figure~\ref{fig:framework} presents the framework, with the inference
procedure detailed in Algorithm~\ref{alg:framework}.

\begin{figure*}[t]
  \centering
  \includegraphics[width=\textwidth, trim={0.6cm 0.6cm 0.6cm 0.6cm},clip]{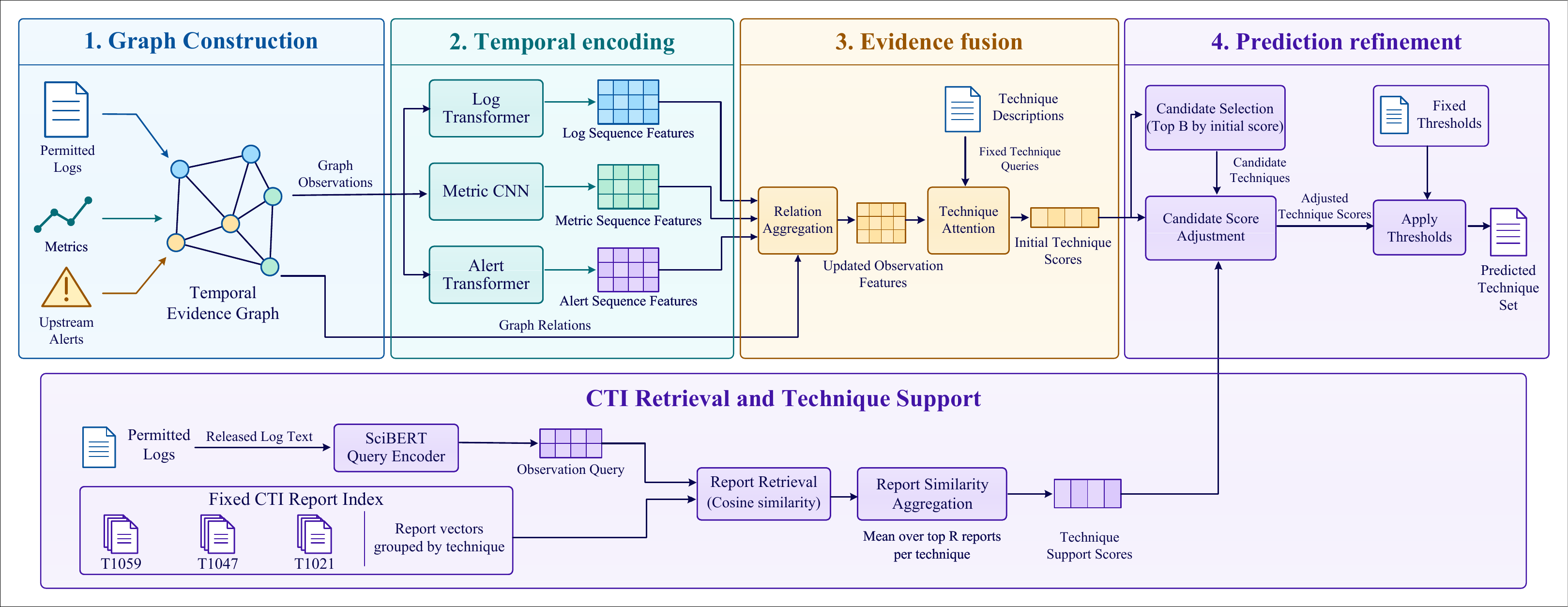}
  \caption{Proposed SUSTAIN-ATT\&CK framework for technique attribution
from released multimodal telemetry. Temporal encoding and evidence
fusion produce telemetry scores. CTI retrieval matches released log
text to technique descriptions in a fixed report index, supplying
support for candidate score adjustment. Frozen thresholds determine
the final technique set.}
  \label{fig:framework}
  \Description{Four stages represent temporal evidence graph
  construction, modality encoding, evidence fusion, and prediction
  refinement. Permitted logs, metrics, and upstream alerts enter
  the graph. Log and alert Transformers and a metric convolutional
  network produce observation representations. Relation aggregation
  and technique attention produce telemetry scores. Released log
  text and a fixed CTI snapshot enter report retrieval through
  separate paths. Retrieved technique support enters score
  adjustment, followed by fixed thresholds and the predicted
  technique set.}
\end{figure*}
\subsection{Temporal Evidence Graph Construction}
\label{subsec:framework_graph}

Graph construction maps the released tuple $E_i^{\pi_L}$ defined
in Section~\ref{sec:system_model} to observation nodes for individual
log records, upstream alerts, and metric time steps. Node contents
comprise released text and associated fields for logs, detector
fields for alerts, and available measurement channels for metrics.
Common attributes retain modality, observation time, source, and
reported entity identifiers without introducing separate entity nodes.
Before encoding, observations are selected under the eligibility
conditions in \eqref{eq:evidence_window} and ordered within
each modality by observation time, which preserves the original
source order of observations sharing the same timestamp.

The graph connects observations through shared entity, temporal
succession, and two proximity relations, as specified in
Table~\ref{tab:graph_relations}. These relations represent entity
associations and temporal structure without implying causality.
The lag parameters satisfy $0<\delta_h<\delta_s$, while each relation
receives zero weight when the corresponding connection conditions
are not satisfied.

Released source references preserve provenance links between alerts
and their source log records only when available metadata identify
the corresponding released records. These links indicate known evidence
dependencies, but do not automatically prevent repeated contributions
during aggregation, while missing references leave dependencies unresolved.
Availability masks identify absent modalities, so missing observations
are not interpreted as numerical measurements or evidence against
a technique.

\begin{table*}[t]
  \centering
  \caption{Connection rules and weights in the temporal evidence graph.}
  \label{tab:graph_relations}
  \begin{tabular*}{\textwidth}{@{\extracolsep{\fill}}
    >{\raggedright\arraybackslash}p{0.22\textwidth}
    >{\raggedright\arraybackslash}p{0.64\textwidth}
    c@{}}
    \toprule
    Relation & Connection conditions & Weight \\
    \midrule
    Shared entity
      & Matching nonzero entity identifiers, subject to a maximum
        lag $\delta_s$ across modalities.
      & $1$ \\
    \addlinespace
    Temporal succession
      & Connection from each observation to the next observation
        within the same modality.
      & $1$ \\
    \addlinespace
    Proximity within $\delta_h$
      & Observations from different modalities share an entity
        and have a lag within $\delta_h$.
      & $1$ \\
    \addlinespace
    Proximity between $\delta_h$ and $\delta_s$
      & Observations from different modalities share an entity
        and have a lag between $\delta_h$ and $\delta_s$.
      & $\exp(-\Delta_{uv}/\delta_s)$ \\
    \bottomrule
  \end{tabular*}
  \par\smallskip
  \begin{minipage}{\textwidth}
    \footnotesize
    $\Delta_{uv}=|\tau(u)-\tau(v)|$ denotes the observation time
    difference, and the lag parameters satisfy $0<\delta_h<\delta_s$.
    Weights apply separately to each relation and are zero when
    the corresponding connection conditions are not satisfied.
  \end{minipage}
\end{table*}

\subsection{Temporal Encoding across Modalities}
\label{subsec:framework_encoding}

The modality encoders transform the ordered observations in
$\mathcal G_i$ into vectors of dimension $d$ for subsequent graph
aggregation. The log encoder applies a token Transformer and masked
mean pooling to each released record. The resulting vectors are combined with
host, source, and time features before a temporal Transformer models
dependencies within the log sequence. The alert encoder combines
embeddings of rule, signature, category, protocol, and asset fields
with numerical attributes and availability masks before temporal
attention. Alert representations retain detector assessments without
treating those assessments as reference technique annotations.

The metric encoder maps standardised measurements, observation masks,
and elapsed sampling gaps to one vector per time step through two
temporal convolution layers with a kernel width of $3$ and GELU activations.
Standardisation parameters are estimated from training observations
only, and observation masks distinguish recorded measurements from
any values assigned to missing entries.

The encoders operate within the eligible window in
\eqref{eq:evidence_window} and reset the temporal state for each
instance. Masks prevent padded positions from contributing to
aggregation, while sequence
limits and metric sampling settings remain fixed during evaluation.
The encoded vector $\mathbf h_u\in\mathbb R^d$ retains the identity
of observation node $u$ for aggregation over the graph relations.

\subsection{Evidence Fusion and CTI Support}
\label{subsec:framework_fusion}

Relation aggregation combines encoded observations through the four
relation types in Table~\ref{tab:graph_relations}. For destination
node $v$, the aggregated message is
\begin{equation}
  \mathbf m_v=
  \sum_{r\in\mathcal R}\tanh(a_r)
  \frac{\sum_u A_r[v,u]W_r\mathbf h_u}
       {\max\{1,\sum_u A_r[v,u]\}},
  \label{eq:framework_message}
\end{equation}
where $\mathcal R$ contains the four relation types and $A_r[v,u]$
is the edge weight from source node $u$ to destination node $v$.
The matrix $W_r$ and scalar $a_r$ are learned parameters for relation $r$.
The matrix transforms the source vector, while $\tanh(a_r)$ is a hyperbolic tangent function and scales
the relation contribution and may be negative.
A node pair contributes separately through
each applicable relation.

The first residual update adds the message to the node vector,
and the second adds a feedforward transformation of the intermediate
vector as follows:
\begin{equation}
  \bar{\mathbf h}_v
  =\operatorname{LN}(\mathbf h_v+\mathbf m_v),
  \label{eq:framework_residual_message}
\end{equation}
\begin{equation}
  \mathbf h'_v
  =\operatorname{LN}\!\left(
    \bar{\mathbf h}_v+\operatorname{FFN}(\bar{\mathbf h}_v)
  \right),
  \label{eq:framework_residual_ffn}
\end{equation}
where $\operatorname{LN}$ applies layer normalisation to each residual sum and
$\operatorname{FFN}$ denotes a feedforward network.
Source references retain known dependencies between alerts and logs,
but relation aggregation does not automatically correct repeated evidence.

Technique attention estimates the contribution of each observation
to a target technique. A projection of the fixed ATT\&CK description for $T_k$ supplies
the query $\mathbf q_k$ for attention over valid observations within
each modality. Attention applies softmax to scaled dot products
between query and key vectors. The weighted sum of value vectors
is added to the query before layer normalisation to obtain $\mathbf v_{ik}^{m}$.
Fusion combines these vectors as
\begin{equation}
  \mathbf f_{ik}=
  \sum_{m\in\mathcal M_i^{+}}\beta_{ik}^{m}\mathbf v_{ik}^{m},
  \label{eq:framework_fusion}
\end{equation}
where $\mathcal M_i^{+}$ contains modalities with valid observations.
For each $m\in\mathcal M_i^{+}$, the weight is
\begin{equation}
  \beta_{ik}^{m}
  =
  \frac{
    \exp\!\left(
      \mathbf q_k^{\top}\mathbf v_{ik}^{m}/\sqrt d+b_m
    \right)
  }{
    \displaystyle\sum_{\ell\in\mathcal M_i^{+}}
    \exp\!\left(
      \mathbf q_k^{\top}\mathbf v_{ik}^{\ell}/\sqrt d+b_\ell
    \right)
  },
  \label{eq:framework_modality_weights}
\end{equation}
where $b_m$ is a learned modality bias.
The fused vector is zero when every modality is absent, although
a classification head with a bias can still assign nonzero scores.
Attention weights indicate model contributions without establishing
independence among evidence sources.

CTI retrieval supplies threat knowledge from the fixed snapshot
$\mathcal K_0$ to support subsequent prediction refinement.
The report index remains distinct from the local evidence graph,
preserving the separation between operational observations and
external attack knowledge~\cite{milajerdi2019poirot}.
A fixed serialisation combines released log messages with available
source, host, time, repetition, and severity attributes.
A frozen SciBERT encoder~\cite{beltagy2019scibert} maps the serialised
text to $\mathbf q_i^{\mathrm{CTI}}$ through masked mean pooling
and vector normalisation. Released log metadata can support serialisation when a message field is absent. The query is zero
when no permitted log observation is available, while available
alerts and metrics still contribute through the modality encoders.
This configuration does not derive CTI queries from alerts or metrics.

The fixed CTI index groups passages by technique and source report.
Normalised passage vectors are averaged within each group and
normalised again to obtain the report vector $\mathbf d_{kj}$
for technique $T_k$ and report $j$. Retrieval assigns the support score
\begin{equation}
  r_{ik}=\frac{1}{|\mathcal J_{ik}|}
    \sum_{j\in\mathcal J_{ik}}
       \max\{0,\cos(\mathbf q_i^{\mathrm{CTI}},\mathbf d_{kj})\},
  \label{eq:framework_retrieval}
\end{equation}
where $\mathcal J_{ik}$ contains the $\min(R,n_k)$ reports ranked
highest by cosine similarity clipped below at zero.
The count $n_k$ denotes the indexed reports for $T_k$, and the
integer $R\geq1$ limits retrieval per technique. Zero similarities
remain in the average when fewer than $\min(R,n_k)$ reports have
positive similarity. A zero query or $n_k=0$ assigns $r_{ik}=0$
without evaluating the cosine or the average over an empty set.
The retrieved subset $\mathcal K_i$ retains the statements and source
identifiers of reports with positive similarity. Grouping passages
limits repeated text from the same report without assuming independence
across reports. A positive score indicates semantic correspondence
with released text without confirming that the technique occurred.

\subsection{Technique Attribution and Prediction Refinement}
\label{subsec:framework_prediction}

Technique attribution estimates initial support for each ATT\&CK technique
from the fused evidence vector $\mathbf f_{ik}$ before CTI support
refines the candidate logits. A linear classification head maps each
vector to a logit $z_{ik}$ and a sigmoid score $s_{ik}=\sigma(z_{ik})$.
The scores are not normalised across techniques because several techniques
may occur in one instance. Applying the thresholds $\gamma_k$ yields
the initial technique set in \eqref{eq:initial_attribution}.
Fixed technique descriptions guide initial scoring through attention,
while retrieved reports contribute only to refinement.

Training minimises asymmetric classification
loss~\cite{ridnik2021asymmetric} over annotated technique labels as follows:
\begin{equation}
  \min_{\theta_{\mathrm{pred}}}\quad
  -\frac{\sum_{i,k}o_{ik}\ell_{ik}}
         {\sum_{i,k}o_{ik}},
  \label{eq:framework_training}
\end{equation}
where $\theta_{\mathrm{pred}}$ contains the trainable attribution
parameters and $o_{ik}$ is the annotation indicator in
Section~\ref{subsec:cti_attribution}. Each annotated label contributes
\begin{equation}
  \ell_{ik}=y_{ik}(1-p_{ik}^{+})^{a_+}\log p_{ik}^{+}
     +(1-y_{ik})(1-p_{ik}^{-})^{a_-}\log p_{ik}^{-},
  \label{eq:framework_asymmetric}   
\end{equation}
where $p_{ik}^{+}=s_{ik}$ and
$p_{ik}^{-}=\min\{1,1-s_{ik}+c\}$.
The offset $0\leq c<1$ modifies the negative term, while
$a_+,a_-\geq0$ are
the focusing parameters for positive and negative labels, respectively. The loss is computed over annotated labels only and requires
$\sum_{i,k}o_{ik}>0$, providing an empirical training surrogate for
the attribution objective in \eqref{eq:attribution_objective}.

Refinement selects the $B$ techniques with the highest initial logits
as the candidate set $\mathcal C_i$, where $B\in\{1,\ldots,K\}$.
A predefined technique order breaks ties between techniques with
equal logits before refinement applies the following CTI adjustment to the fixed candidate set:
\begin{equation}
  \widetilde z_{ik}=z_{ik}+
   \alpha\,\mathbf 1[T_k\in\mathcal C_i]b_{ik}w_{ik}r_{ik},
  \label{eq:framework_adjustment}
\end{equation}
where $\alpha\geq0$ is the adjustment coefficient and
$b_{ik}=\mathbf 1[\mathbf q_i^{\mathrm{CTI}}\neq\mathbf0]
\mathbf 1[n_k>0]$ indicates query and report availability. The gate $w_{ik}\in[0,1]$ combines relative retrieval
support, indexed report count,
and the concentration of candidate scores as
\begin{equation}
  w_{ik}=c_i
    \left[\rho+(1-\rho)\frac{r_{ik}}{r_i^{\max}}\right]
    \min\left\{1,
      \frac{\log(1+n_k)}{\log(1+n_{\mathrm{sat}})}\right\},
  \label{eq:framework_gate}    
\end{equation}
where $r_i^{\max}=\max_{1\leq\ell\leq K}r_{i\ell}$ and the
ratio $r_{ik}/r_i^{\max}$ is zero when $r_i^{\max}=0$.
The constant $\rho\in(0,1)$ specifies a common lower bound for the
relevance and concentration factors, and $n_{\mathrm{sat}}\geq1$
is a fixed reference report count.
The concentration factor is
\begin{equation}
  c_i=
  \begin{cases}
    \rho+(1-\rho)\left[1-\dfrac{H(\mathbf a_i)}{\log B}\right],
      & B>1,\\[2pt]
    1, & B=1,
  \end{cases}    
\end{equation}
where $\mathbf a_i$ is the softmax distribution over the initial
candidate logits and $H$ denotes entropy.
The gate determines the adjustment magnitude without estimating
the trustworthiness of CTI sources.

The final prediction applies the initial decision thresholds to
the adjusted sigmoid scores \footnote{Validation data determine
$\gamma_k$ and $\alpha$, while evaluation keeps the model,
preprocessing, CTI, and decision settings fixed.
Threshold selection does not establish probability
calibration.} as follows:
\begin{equation}
  \widehat Y_i=
  \{T_k\in\mathcal T\mid\sigma(\widetilde z_{ik})\geq\gamma_k\}.
  \label{eq:framework_final}
\end{equation}
The nonnegative update retains every initial attribution and permits
additions only among candidates with positive CTI support.
The support criterion in \eqref{eq:refinement_support}
is instantiated by
$g_\eta(T_k,\mathcal G_i,\mathcal K_i)=
\mathbf 1[b_{ik}=1\land r_{ik}>0]$.
This rule can recover missed techniques but cannot remove false
attributions already present in $\widehat Y_i^{(0)}$. Algorithm~\ref{alg:framework} summarises the inference procedure
for the configuration in Fig.~\ref{fig:framework}.

%

\begin{algorithm}[t]
  \caption{SUSTAIN-ATT\&CK inference}
  \label{alg:framework}
  \noindent\begin{minipage}{\linewidth}
    \raggedright
    \setlength{\parindent}{0pt}
    \textbf{Input}\enspace Released evidence $E_i^{\pi_L}$,
    model and preprocessing parameters,
    technique descriptions, CTI index, $B$, $R$, $\alpha$, and
    $\{\gamma_k\}_{k=1}^{K}$.\par
    \textbf{Output}\enspace Technique set $\widehat Y_i$.\par
  \end{minipage}\par
  \begin{algorithmic}[1]
    \algsetup{linenodelimiter=.}
    \STATE Construct the ordered graph $\mathcal G_i$ under
      \eqref{eq:evidence_window} and Table~\ref{tab:graph_relations}.
    \STATE Encode observations and apply relation aggregation
      and residual updates by \eqref{eq:framework_message}.
    \STATE Set $\mathbf f_{ik}=\mathbf0$ if no modality is available.
      Otherwise apply technique attention and \eqref{eq:framework_fusion}.
    \STATE Estimate initial logits $z_{ik}$ for all techniques.
    \STATE Select the $B$ techniques with largest logits as $\mathcal C_i$,
      breaking ties by increasing technique index.
    \STATE Set $\mathbf q_i^{\mathrm{CTI}}=\mathbf0$ if logs are unavailable.
      Otherwise encode released log fields through frozen SciBERT.
    \STATE Retrieve $\mathcal K_i$ and scores $r_{ik}$ by
      \eqref{eq:framework_retrieval} for all $K$ techniques,
      assigning zero support to unavailable queries or reports.
    \STATE Evaluate candidate gates $w_{ik}$ by
      \eqref{eq:framework_gate}.
    \STATE Adjust candidate logits by
      \eqref{eq:framework_adjustment}, retaining all other logits.
    \RETURN $\widehat Y_i=\{T_k\in\mathcal T\mid
      \sigma(\widetilde z_{ik})\geq\gamma_k\}$.
  \end{algorithmic}
\end{algorithm}

\section{Experimental Evaluation}
\label{sec:evaluation}

\subsection{Experimental Setup}
\label{subsec:experimental_setup}
We evaluate the proposed SUSTAIN-ATT\&CK through both simulation and a real-world testbed experimentation. We use the 
country-scale telecom experimentation platform called JOINER. 
The evaluation comprises $60$ CAM-LDS windows and $71$ JOINER
windows over $81$ ATT\&CK parent techniques across three random seeds.
The experimental setup using the JOINER platform comprises three cities, Bristol, Cambridge, and Cranfield, in the UK, and connects edge virtual machines in Cranfield and Cambridge to
a cloud attribution service in Bristol. Evaluation holds the selected model, CTI adjustment coefficient, technique thresholds, training normalisation statistics, and CTI collection fixed~\cite{arp2022dos}.
Restriction experiments withhold nested subsets corresponding to
specified percentages of records in a designated private log pool
while retaining other permitted logs, metrics, and upstream alerts.
Macro-F1 and Micro-F1 summarise attribution performance, complemented
by micro precision and micro recall.
Appendix~\ref{app:setup_details} details the testbed implementation, restriction procedure, and metric definitions.

\begin{table}[t]
  \caption{Technique attribution without log withholding.}
  \label{tab:attribution_performance}
  \centering
  \small
  \setlength{\tabcolsep}{2pt}
  \begin{tabular*}{\linewidth}{@{\extracolsep{\fill}}lrrrr@{}}
    \toprule
    & \multicolumn{2}{c}{CAM-LDS} & \multicolumn{2}{c}{JOINER Testbed} \\
    \cmidrule(lr){2-3}\cmidrule(l){4-5}
    Method\textsuperscript{$\star$} & \shortstack{Macro-\\F1} & \shortstack{Micro-\\F1}
           & \shortstack{Macro-\\F1} & \shortstack{Micro-\\F1} \\
    \midrule
    CAM-LDS LLM~\cite{landauer2026camlds} & .0115 & .1356 & .0071 & .0602 \\
    KnowHow~\cite{meng2025knowhow} & .0040 & .0377 & .0042 & .0176 \\
    TechniqueRAG~\cite{lekssays2025techniquerag} & .0029 & .0305 & .0252 & .0682 \\
    SUSTAIN-ATT\&CK & \textbf{.4252} & \textbf{.7218}
                    & \textbf{.3045} & \textbf{.6904} \\
    \bottomrule
  \end{tabular*}\par\smallskip
  \begin{minipage}{\linewidth}
    \footnotesize
    \textsuperscript{$\star$}\,Baselines received identical window text and fitted no thresholds.
    CAM-LDS LLM retained Qwen3-8B's top prediction. KnowHow returned up
    to five dictionary matches. TechniqueRAG prompted Ministral-8B with
    three BM25-retrieved descriptions reranked by Qwen3-8B. SUSTAIN-ATT\&CK
    included metrics and applied thresholds calibrated on CAM-LDS.
  \end{minipage}
\end{table}

\subsection{Technique Attribution Performance}
\label{subsec:attribution_performance}
Table~\ref{tab:attribution_performance} compares the complete framework
against three adapted baselines without additional withholding.
SUSTAIN-ATT\&CK achieves the highest Macro-F1 and Micro-F1 on both
datasets. Micro-F1 exceeds the best adapted baseline by $58.62$
percentage points on CAM-LDS and $62.22$ points on JOINER.
Figure~\ref{fig:attribution_confusion} shows that missed technique
assignments account for $28.89\%$ of positive references on CAM-LDS
and $41.74\%$ on JOINER. 
Appendix~\ref{app:attribution_details}
details the complete metric comparison and conditional technique
confusion analyses. Appendix~\ref{app:ablation_details} shows component-wise ablation studies without privacy restriction.

\begin{figure}[t]
  \centering
  \includegraphics[width=\linewidth,trim=4bp 4bp 6bp 2bp,clip]{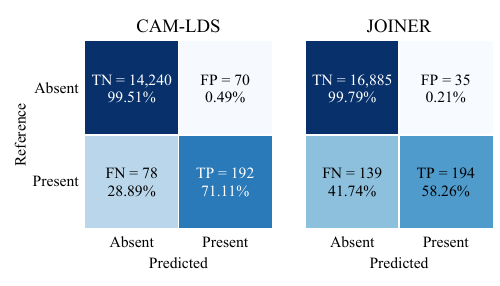}
  \caption{Confusion Matrices of Binary Threat Hunting.
   Rows and columns indicate status of reference and prediction.}
  \label{fig:attribution_confusion}
  \Description{Two confusion matrices compare CAM-LDS and the JOINER
  emulation. CAM-LDS has 192 true positives, 78 false negatives,
  70 false positives, and 14240 true negatives. JOINER has 194 true
  positives, 139 false negatives, 35 false positives, and 16885 true
  negatives.}
\end{figure}

\subsection{Ablation Studies}
\label{subsec:component_ablation}
All reported ablations have lower Micro-F1 than the completed
framework on both datasets. The largest gaps are 13.94 percentage
points without CTI support on CAM-LDS and 8.00 points without
temporal encoding on JOINER.
Removing metrics raises Macro-F1 only on JOINER, indicating that
component benefits depend on the dataset and evaluation metric.
Appendix~\ref{app:ablation_details} presents the complete comparisons
in Table~\ref{tab:component_ablation}.

\subsection{Robustness to Restrictions on Private Logs}
\label{subsec:restriction_robustness}
Figure~\ref{fig:restriction_robustness} shows that Micro-F1 decreases
from $0.7218$ to $0.4267$ on CAM-LDS and from $0.6904$ to $0.4000$ on
JOINER as withholding increases from $0\%$ to
$100\%$ of the private log pool. CTI support improves Micro-F1
at every evaluated level, although the advantage narrows under
stronger restrictions. At approximately $75\%$ withholding, removing
alerts reduces Micro-F1 from $0.5488$ to $0.2878$ on CAM-LDS and
from $0.5694$ to $0.3140$ on JOINER, highlighting their contribution
when fewer private logs remain accessible.
Appendix~\ref{app:restriction_details} provides additional analysis of CTI support and metric inputs under private log restrictions.

\begin{figure}[t]
  \centering
  \includegraphics[width=\columnwidth, trim=4bp 6bp 2bp 1bp,
      clip]{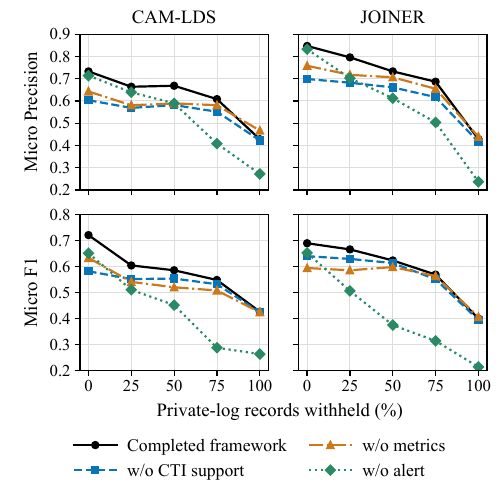}
  \caption{Technique attribution under log restrictions. Record withholding preserves Wazuh alerts, including available rule
    identifiers, severity, and event text. Suricata logs remain available
    without alerts.}
  \label{fig:restriction_robustness}
  \Description{Four line plots compare the completed framework
  and variants without metrics, CTI support, or alerts as the
  percentage of withheld private log records increases.
  CAM-LDS appears on the left and JOINER on the right.
  Micro precision appears above Micro-F1.}
\end{figure}

\section{Discussion and Limitation}

The results support combining permitted logs, metrics, alerts, and
CTI for technique attribution under restricted log access, although
the contribution of individual components varies across datasets.
Evaluation focuses on CAM-LDS and the
corresponding JOINER implementation, so generalisation to other attack
scenarios requires further evaluation.
The restriction experiments retain metrics and upstream alerts,
leaving robustness to simultaneous loss of multiple modalities
unestablished. CTI refinement also depends on the technique coverage
and relevance of the fixed report collection, as well as the
released log content available for retrieval. Future work will assess additional attack scenarios and the effects
of telemetry availability and CTI updates.

\section{Conclusion}

SUSTAIN-ATT\&CK integrates temporal graph modeling of permitted logs,
metrics, and alerts with CTI retrieval for ATT\&CK technique
attribution under restricted log access. Without additional log
withholding, the framework achieves Micro-F1 scores of $72.18\%$
on CAM-LDS and $69.04\%$ on JOINER, outperforming the evaluated
baseline adaptations. Component ablations identify complementary
contributions from operational evidence and CTI, and restriction experiments further
show that combining these evidence sources mitigates attribution
degradation as access to private logs decreases.

%
\begin{acks}
This work was supported by the Engineering and Physical Sciences Research Council (grant number UKRI6672). This work was also supported by  \grantsponsor{innovateuk}{Innovate UK}
{https://www.ukri.org/councils/innovate-uk/}
as part of the SUSTAINET-guarDian project
(project reference \grantnum{innovateuk}{600671}).
\end{acks}

\printbibliography









\clearpage
\endgroup
\appendix

\section{Additional Evaluation Details}
\label{app:evaluation_details}

\subsection{Experimental Settings}
\label{app:setup_details}

Table~\ref{tab:experimental_setup} summarises the computing environment
and the recorded CAM-LDS partition~\cite{landauer2026camlds}.
This partition describes the full corpus, while the comparisons in
Section~\ref{sec:evaluation} concern the selected scenario windows
and the corresponding JOINER testbed implementation.

\begin{figure}[t]
  \centering
  \includegraphics[width=0.7\columnwidth, trim=4bp 5bp 6bp 9bp,
      clip]{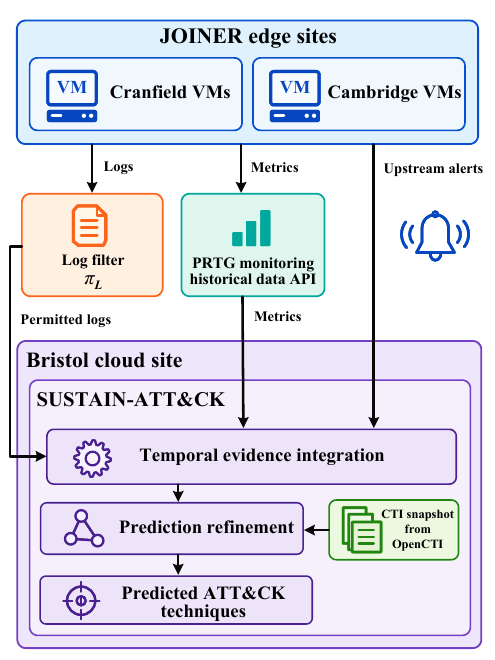}
  \caption{SUSTAIN-ATT\&CK implementation on JOINER.}
  \label{fig:joiner_implementation}
  \Description{Edge virtual machines at Cranfield and Cambridge
  supply three evidence streams. A log filter forwards permitted logs,
  PRTG monitoring supplies metrics through a historical data API,
  and upstream alerts bypass the log filter. SUSTAIN-ATT\&CK at
  Bristol integrates the three evidence streams over time and refines
  technique predictions with a fixed CTI snapshot from OpenCTI.
  The output is the predicted ATT\&CK technique set. The filter and
  monitoring positions indicate evidence flow rather than physical
  hosting.}
\end{figure}

SUSTAIN-ATT\&CK is implemented on JOINER, a national experimentation
platform. Figure~\ref{fig:joiner_implementation} shows edge virtual
machines at Cranfield and Cambridge connected to the Bristol cloud
site. The log filter enforces $\pi_L$ and forwards permitted logs.
PRTG\footnote{https://www.paessler.com/prtg} supplies metrics through a historical data API, while upstream
alerts bypass the log filter. SUSTAIN-ATT\&CK integrates these
evidence streams over time at Bristol before refining technique
predictions with a fixed CTI snapshot collected from OpenCTI.


Offline scoring assumes that
permitted observations assigned to an attack step are available at
the interval endpoint. Released annotations define the positive
techniques for each window, and unlisted techniques receive negative
labels under this scoring assumption.

Validation selects the trained model and CTI adjustment coefficient
$\alpha$, while a separate calibration set determines the technique
thresholds~\cite{arp2022dos}. Each configuration retains the
selected weights and decision settings during inference.

Restriction experiments select records from a designated private
pool containing authentication, audit/process, and application/web
logs. Seeded selections define nested subsets, so records withheld at a
lower level remain withheld at each higher level. The selections
remain consistent across the windows and the compared methods. Each
withholding percentage measures the fraction of records removed from
this pool.
At 100\% withholding, the evaluation still retains other permitted
logs, metrics, and upstream alerts. The CTI encoder constructs
retrieval queries from the released logs available at each level.

Macro-F1 gives equal weight to the F1 score of each technique.
Micro precision (Micro-P), micro recall (Micro-R), and Micro-F1 are calculated from
total counts of true positives, false positives, and false negatives
across windows and techniques. For each technique, average precision
assesses the ranking of windows by the corresponding scores.
Mean average precision (mAP) is the mean of these average precision scores. Undefined
technique metrics receive zero within the fixed label vocabulary.

\begin{table}[t]
  \caption{Additional experimental settings.}
  \label{tab:experimental_setup}
  \centering
  \small
  \setlength{\tabcolsep}{3pt}
  \begin{tabular}{@{}
    >{\raggedright\arraybackslash}p{0.34\linewidth}
    >{\raggedright\arraybackslash}p{0.60\linewidth}@{}}
    \toprule
    Setting & Specification \\
    \midrule
    Computing environment & NVIDIA L40S, PyTorch~2.0.1, CUDA~11.8 \\
    CAM-LDS corpus & 883 attack steps, 7 scenarios, 34 variants \\
    Recorded corpus partition\textsuperscript{$\star$} & Training 621, validation 71, calibration 60, evaluation 131 \\
    ATT\&CK release & Version 18.1 \\
    CTI configuration & $B=15$ candidates, $R=5$ reports per technique \\
    Nominal withholding & $0\%$, $25\%$, $50\%$, $75\%$, $100\%$ of private pool \\
    Random seeds & 1729, 1730, 1731 \\
    \bottomrule
  \end{tabular}
  \par\smallskip
  \begin{minipage}{\linewidth}
    \footnotesize
    \textsuperscript{$\star$}\,Splits separate steps across variants and scenarios.
    CAM-LDS scores 60 calibration windows. JOINER replays 71 validation
    windows with frozen CAM-LDS weights and thresholds. At $0\%$ additional
    withholding, standard deviations across seeds for Macro-F1 / Micro-F1
    are $0.0078/0.0180$ on CAM-LDS, and $0.0055/0.0072$ on JOINER. Scenario resampling gives exploratory $95\%$ confidence
    intervals for pooled Micro-F1 of $[0.538,0.793]$ (CAM-LDS) and
    $[0.572,0.815]$ (JOINER).
  \end{minipage}
\end{table}


\subsection{Additional Attribution Results}
\label{app:attribution_details}

Table~\ref{tab:attribution_performance_full} complements the main F1
comparison through precision, recall, and ranking performance for
adaptations of CAM-LDS LLM~\cite{landauer2026camlds},
KnowHow~\cite{meng2025knowhow}, and
TechniqueRAG~\cite{lekssays2025techniquerag}.
SUSTAIN-ATT\&CK has higher Micro-P but lower Micro-R
on JOINER testbed implementation than on CAM-LDS. The assignment counts in
Figure~\ref{fig:attribution_confusion} assess each technique separately
within each window. Negative reference assignments correspond to
techniques absent from the released annotations, so these entries
do not identify benign windows.

\begin{figure}[t]
  \centering
  \begin{subfigure}[t]{\linewidth}
    \centering
    \includegraphics[
      width=0.8\linewidth,
      trim=0bp 20bp 0bp 22bp,
      clip
    ]{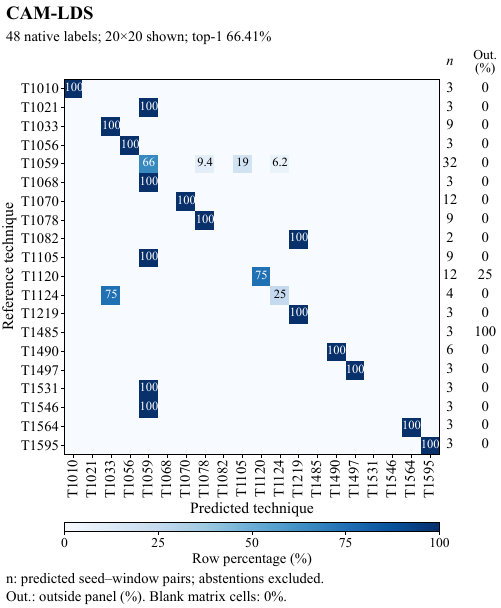}
    \caption{CAM-LDS}
    \label{fig:technique_confusion_cam_lds}
  \end{subfigure}
  \par\medskip
  \begin{subfigure}[t]{\linewidth}
    \centering
    \includegraphics[
      width=0.8\linewidth,
      trim=0bp 20bp 0bp 22bp,
      clip
    ]{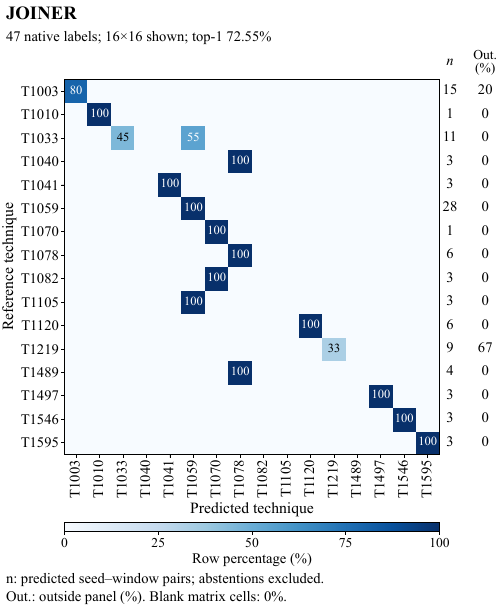}
    \caption{JOINER}
    \label{fig:technique_confusion_joiner}
  \end{subfigure}

  \caption{Technique confusion on CAM-LDS and
  JOINER.}
  \label{fig:technique_confusion}
  \Description{Two vertically stacked conditional technique confusion
  matrices display 20 techniques for CAM-LDS (top) and 16 for
  JOINER (bottom). Rows denote the annotated technique and columns
  denote the selected predicted technique. Nine CAM-LDS outcomes
  labeled T1105 select T1059. Six of eleven retained JOINER outcomes
  labeled T1033 select T1059. Sidebars show predictions outside
  the displayed techniques.}
\end{figure}

Figure~\ref{fig:technique_confusion} provides a more focused analysis
of confusion between techniques. The diagnostic first selects windows
containing exactly one annotated technique. Each window is evaluated
across three seeds, and each seed contributes a separate prediction
outcome for that same window. The analysis then retains outcomes
containing at least one accepted prediction and selects one accepted
technique from each retained outcome.

Evaluation across three seeds yields $132$ outcomes from $44$ CAM-LDS
windows and $162$ outcomes from $54$ JOINER testbed windows. Row normalisation includes $128$ CAM-LDS outcomes and $102$ JOINER testbed
outcomes that contain accepted prediction. Each row summarises the selected
predictions for one annotated technique, while the sidebars report
selections outside the displayed techniques. Outcomes without 
accepted predictions do not contribute to the matrix. The diagonal
percentages consequently describe correct selections among retained
outcomes and do not measure recall over all evaluated windows.

\begin{table}[t]
  \caption{Additional technique attribution metrics.}
  \label{tab:attribution_performance_full}
  \centering
  \small
  \setlength{\tabcolsep}{3pt}
  \begin{tabular*}{\linewidth}{@{\extracolsep{\fill}}lrrr@{}}
    \toprule
    Method & Micro-P & Micro-R & mAP \\
    \midrule
    \multicolumn{4}{@{}l}{\emph{CAM-LDS}} \\
    CAM-LDS LLM & .2857 & .0889 & .0529 \\
    KnowHow & .0328 & .0444 & .0634 \\
    TechniqueRAG & .0488 & .0222 & .0875 \\
    SUSTAIN-ATT\&CK & \textbf{.7328} & \textbf{.7111} & \textbf{.3780} \\
    \addlinespace
    \multicolumn{4}{@{}l}{\emph{JOINER Testbed Implementation}} \\
    CAM-LDS LLM & .0909 & .0450 & .0758 \\
    KnowHow & .0131 & .0270 & .0909 \\
    TechniqueRAG & .0923 & .0541 & .0913 \\
    SUSTAIN-ATT\&CK & \textbf{.8472} & \textbf{.5826} & \textbf{.3609} \\
    \bottomrule
  \end{tabular*}
  \par\smallskip
  \begin{minipage}{\linewidth}
    \footnotesize
    P and R denote precision and recall. mAP is calculated from
    SUSTAIN-ATT\&CK scores before refinement, KnowHow phrase counts,
    and generator likelihoods for CAM-LDS LLM and TechniqueRAG.
  \end{minipage}
\end{table}

\subsection{Ablation Studies}
\label{app:ablation_details}

Table~\ref{tab:component_ablation} compares component configurations
at zero additional private log withholding. Each ablated configuration
has lower Micro-F1 than the completed framework on both evaluation
sets. The largest differences are from CTI support on CAM-LDS and
temporal encoding on JOINER.

Removing alerts or graph aggregation lowers both F1 measures on
both evaluation sets. Removing metrics also lowers Micro-F1 on both
sets, but slightly raises Macro-F1 on JOINER. The latter comparison
illustrates why both F1 measures are reported. An improvement in
performance averaged equally across techniques can coincide with
lower performance calculated from counts across all windows and
techniques.

\begin{table}[t]
  \caption{Component ablation without privacy restriction.}
  \label{tab:component_ablation}
  \centering
  \small
  \setlength{\tabcolsep}{2pt}
  \begin{tabular*}{\linewidth}{
    @{\extracolsep{\fill}}lrrrr@{}
  }
    \toprule
    & \multicolumn{2}{c}{CAM-LDS}
    & \multicolumn{2}{c}{JOINER Testbed} \\
    \cmidrule(lr){2-3}\cmidrule(l){4-5}
    Configuration
      & \shortstack{Macro-\\F1}
      & \shortstack{Micro-\\F1}
      & \shortstack{Macro-\\F1}
      & \shortstack{Micro-\\F1} \\
    \midrule
    Completed Framework
      & .4252 & .7218 & .3045 & .6904 \\
    w/o CTI support
      & .3156 & .5824 & .3009 & .6407 \\
    w/o metrics
      & .4119 & .6916 & .3072 & .6394 \\
    w/o alerts
      & .3584 & .6519 & .2767 & .6533 \\
    w/o temporal encoding
      & .3822 & .6920 & .2892 & .6104 \\
    w/o graph aggregation
      & .3888 & .7004 & .2983 & .6784 \\
    \bottomrule
  \end{tabular*}
\end{table}

\subsection{Additional Restriction Analysis}
\label{app:restriction_details}

The restriction experiments assess how attribution changes as
additional records are withheld from the designated private log pool.
Figure~\ref{fig:restriction_robustness} shows that Micro-P
declines from $0.7328$ to $0.4275$ on CAM-LDS and from $0.8472$ to $0.4281$
on JOINER as withholding increases from $0\%$ to $100\%$.
The Micro-F1 advantage over the configuration without CTI support
decreases from $13.94$ to $0.24$ percentage points on CAM-LDS and from
$4.97$ to $0.57$ points on JOINER testbed. CTI support retains a positive score
difference at complete withholding, although the measured advantage
is small on both evaluation sets.

Removing metric inputs during inference increases Micro-P
on both evaluation sets at complete withholding. Micro-F1 rises
from $0.4000$ to $0.4065$ on JOINER testbed but falls from $0.4267$ to $0.4242$
on CAM-LDS. Micro-F1 reflects both precision and recall, so the higher precision
after metric removal does not ensure higher Micro-F1. These comparisons assess sensitivity to metric availability
while retaining the trained model.

\end{document}